\documentclass[pdflatex,sn-nature]{sn-jnl}

\usepackage{graphicx}
\usepackage{amsmath,amssymb}
\usepackage{bm}
\usepackage{siunitx}
\usepackage{xcolor}
\usepackage{booktabs}
\usepackage{multirow}
\usepackage{hyperref}

\title{Continuous-wave squeezing with on-chip pump generation in a high-gain lithium niobate circuit}

\author[1]{\fnm{Kazuki} \sur{Hirota}}

\author[1,2]{\fnm{Michael S.} \sur{Bullock}}

\author[3]{\fnm{Parash} \sur{Thapalia}}

\author[1]{\fnm{Aditya} \sur{Tripathi}}

\author[4]{\fnm{Jaber} \sur{Balalhabashi}}

\author[1]{\fnm{Robert} \sur{Kwolek}}

\author[3]{\fnm{Pooja} \sur{Kulkarni}}

\author[1]{\fnm{Shion} \sur{Eto}}

\author[1]{\fnm{Rintaro} \sur{Tsuchida}}

\author[3,5]{\fnm{Sasan} \sur{Fathpour}}

\author*[1,2,4,6]{\fnm{Rajveer} \sur{Nehra}}
\email{rajveernehra@umass.edu}

\affil[1]{
\orgdiv{Department of Electrical and Computer Engineering},
\orgname{University of Massachusetts Amherst},
\orgaddress{
\city{Amherst},
\state{MA},
\postcode{01003},
\country{USA}}
}

\affil[2]{
\orgdiv{Manning College of Information and Computer Sciences},
\orgname{University of Massachusetts Amherst},
\orgaddress{
\city{Amherst},
\state{MA},
\postcode{01003},
\country{USA}}
}

\affil[3]{
\orgdiv{CREOL, The College of Optics and Photonics},
\orgname{University of Central Florida},
\orgaddress{
\city{Orlando},
\state{FL},
\postcode{32816},
\country{USA}}
}

\affil[4]{
\orgdiv{Materials Science and Engineering Graduate Program},
\orgname{University of Massachusetts Amherst},
\orgaddress{
\city{Amherst},
\state{MA},
\postcode{01003},
\country{USA}}
}

\affil[5]{
\orgdiv{Department of Electrical and Computer Engineering},
\orgname{University of Central Florida},
\orgaddress{
\city{Orlando},
\state{FL},
\postcode{32816},
\country{USA}}
}

\affil[6]{
\orgdiv{Department of Physics},
\orgname{University of Massachusetts Amherst},
\orgaddress{
\city{Amherst},
\state{MA},
\postcode{01003},
\country{USA}}
}

\begin{document}

\abstract{\unboldmath
Squeezed light is a central resource for quantum sensing and continuous-variable (CV)
quantum information processing, yet its integration into scalable photonic
circuits is constrained by the competing requirements of strong nonlinear
interaction, optical loss, and pump power levels.
Here, we demonstrate an integrated traveling-wave squeezed-light source in
thin-film lithium niobate driven by a continuous-wave fundamental pump
at telecom wavelength. Two sidewall-poled waveguides and cascaded wavelength-selective couplers
designed using fast quasi-adiabatic dynamics integrate second-harmonic
generation, filtering and routing, and parametric amplification. We directly measure $1.0~\mathrm{dB}$ of squeezing and $4.6~\mathrm{dB}$ of
anti-squeezing, with squeezing observed over
$500~\mathrm{MHz}$ bandwidth using an off-chip homodyne detector. From independent characterization of losses and overall detection efficiency, we infer $8.7~[8.3, 9.1]~\mathrm{dB}$ ($95\%$ confidence interval) on-chip squeezing and anti-squeezing of $9.5~[9.1, 9.9]~\mathrm{dB}$, which is consistent with the measured phase-sensitive gain of $9.11~\mathrm{dB}$. Optical parametric generation and non-degenerate gain measurements indicate a gain bandwidth exceeding 10~THz. Our results demonstrate building blocks for CV quantum information systems for computing, sensing, and communication applications.}


\maketitle

\section*{Introduction}

Squeezed states of light exhibit quantum fluctuations below the vacuum limit
in one field quadrature and constitute a fundamental resource for
quantum sensing and continuous-variable (CV) quantum information
processing. They have enhanced the sensitivity of gravitational-wave detectors~\cite{aasi2013}, supplied the inputs to large-scale Gaussian boson sampling experiments~\cite{madsen2022,liu2026gaussian}, and enabled the deterministic generation of two-dimensional CV cluster states~\cite{asavanant2019,larsen2019}. Moreover, their combination with
interferometry and photon-number-resolving detection has enabled
the conditional preparation of optical Gottesman--Kitaev--Preskill
qubits~\cite{larsen2025}.
Bringing these capabilities onto a common nanophotonic platform requires
preserving quantum correlations through generation,
filtering, routing, and measurement.

The performance of an integrated squeezer depends jointly on nonlinear
interaction strength and optical loss. Tight confinement and extended
interaction lengths enhance parametric gain, whereas propagation losses
couple vacuum fluctuations into the generated field and reduce the
accessible squeezing~\cite{caves1982,vahlbruch2016,nehra2022few}.
Resonant enhancement has enabled substantial progress in integrated
squeezed-light sources, particularly in silicon-nitride platforms
employing third-order nonlinearities~\cite{zhao2020near,
zhang2021squeezed,shen2025strong,chen2026heterogeneously,liu2026squeezed}. Resonators increase the interaction
strength at moderate pump powers, but their spectral response and
operating conditions remain tied to cavity resonances. Arrays of such sources consequently require coordinated spectral alignment and
stabilization, which introduces substantial control overhead and makes it challenging to integrate many squeezers into large-scale photonic circuits.

Traveling-wave interactions provide a complementary
architecture in which phase matching and dispersion govern the
interaction bandwidth. Conventional periodically poled lithium niobate (PPLN) waveguides with large mode areas
have recently demonstrated strong continuous-wave (CW) squeezing and broadband
parametric gain~\cite{kashiwazaki2021fabrication,
hirota2026generation}. Extending these capabilities to densely
integrated circuits motivates lithographically defined waveguides
with tight mode confinement and flexible dense routing.
Thin-film lithium niobate (TFLN) combines a strong second-order nonlinearity
with subwavelength confinement, dispersion engineering, and ultrafast
electro-optic control, providing a platform for integrating nonlinear
quantum sources with programmable photonic circuitry~\cite{boes2023lithium,
wang2018integrated,arab2023thin,Karami2026}. Recent TFLN circuits have integrated on-chip second-harmonic generation (SHG) with traveling-wave squeezing~\cite{stokowski2023} or resonant squeezing and homodyne optics~\cite{park2024}, demonstrating approximately $0.12$ and $0.55~\mathrm{dB}$ of detected squeezing, respectively.

The cascade of SH pump generation, filtering, and squeezing generation imposes requirements beyond those of isolated
devices. The two nonlinear sections must operate at
compatible phase-matching conditions; the generated SH pump must reach the amplifier efficiently, and residual
fundamental-harmonic (FH) light must be suppressed to limit
unwanted seeding and technical-noise contamination. At the fabrication
level, nanoscale thickness variations perturb quasi-phase matching
and limit the coherent interaction length~\cite{chen2024adapted, tripathi2026}.
Conventional etching after domain inversion can also introduce domain-dependent
sidewall corrugations~\cite{tripathi2026}, with scattering particularly
consequential in narrow, strongly confined
waveguides, and it makes phase-matching multiple nonlinear sections challenging in the presence of fabrication error~\cite{khalatpour2026roughness, tripathi2026}. Sidewall poling addresses
this limitation by defining the waveguides before domain
inversion, allowing domain engineering to be combined with
previously fabricated nonlinear and passive circuit
elements~\cite{Franken2026, tripathi2026,sabatti2025nanodomain}.

Here, we demonstrate a sidewall-poled TFLN circuit that combines
on-chip SH pump generation with large single-pass parametric
gain and stronger detected squeezing than the earlier integrated
SHG--squeezing demonstrations. Two $1.9$-cm-long adaptively poled
waveguides are connected by high-extinction cascaded wavelength-selective couplers
designed using fast quasi-adiabatic dynamics~\cite{kwolek2026ultra}. The first section (SHG-PPLN)
frequency doubles a CW telecom input near $1550~\mathrm{nm}$;
the routing network suppresses residual FH light and delivers the
generated $775$-nm pump to the second section (OPA-PPLN) for parametric
downconversion. Both nonlinear stages operate without resonant
enhancement. We measure $9.11~\mathrm{dB}$ phase-sensitive
amplification and directly detect approximately $1.0~\mathrm{dB}$
of squeezing and $4.6~\mathrm{dB}$ of anti-squeezing using off-chip
balanced homodyne detection. We observe uniform squeezing
at analysis frequencies up to $500~\mathrm{MHz}$, while optical
parametric generation and non-degenerate gain measurements indicate a bandwidth exceeding $10~\mathrm{THz}$. The tight optical confinement yields SHG efficiencies as high as $1260\pm77~\%\,\mathrm{W}^{-1}$ and $1878\pm125~\%\,\mathrm{W}^{-1}$ for the $1.9$-cm-long SHG-PPLN and OPA-PPLNs, respectively, an order of magnitude higher than conventional LN waveguides with large mode areas.

We further connect the detected squeezing to the independently
characterized circuit loss and overall detection efficiency.
Bidirectional nonlinear measurements determine
chip-to-fiber transmission, ring-resonator measurements quantify
propagation loss, and homodyne calibration establishes detection
efficiency. Jointly fitting the measured squeezed and anti-squeezed
variances with a model that includes distributed loss during generation,
with parametric gain as the only free parameter, yields inferred
on-chip squeezing of $8.7~[8.3, 9.1]~\mathrm{dB}$, where brackets denote the
$95\%$ confidence interval.
The parametric gain extracted from this fit is consistent with the
independently measured classical phase-sensitive amplification (PSA)
gain of $9.11\pm0.14~\mathrm{dB}$.

Independent characterization of PPLNs indicates that stronger nonlinear
interactions are accessible than those achieved at the joint operating
point of the squeezing circuit. Thermal alignment of the two nonlinear stages and fabrication of improved fiber-to-chip couplers offer a route to higher gain, with our circuit projecting a maximum
gain of more than $20~\mathrm{dB}$ at current FH pump powers. By combining pump preparation,
wavelength-selective routing and broadband parametric interactions
in a fully traveling-wave circuit, our work provides a
telecom-driven building block for time- and frequency-multiplexed quantum
sensing and continuous-variable photonic processing.

\section*{Results}
\subsection*{Squeezed light generation circuit}

\begin{figure}
    \centering
    \includegraphics[width=\textwidth]{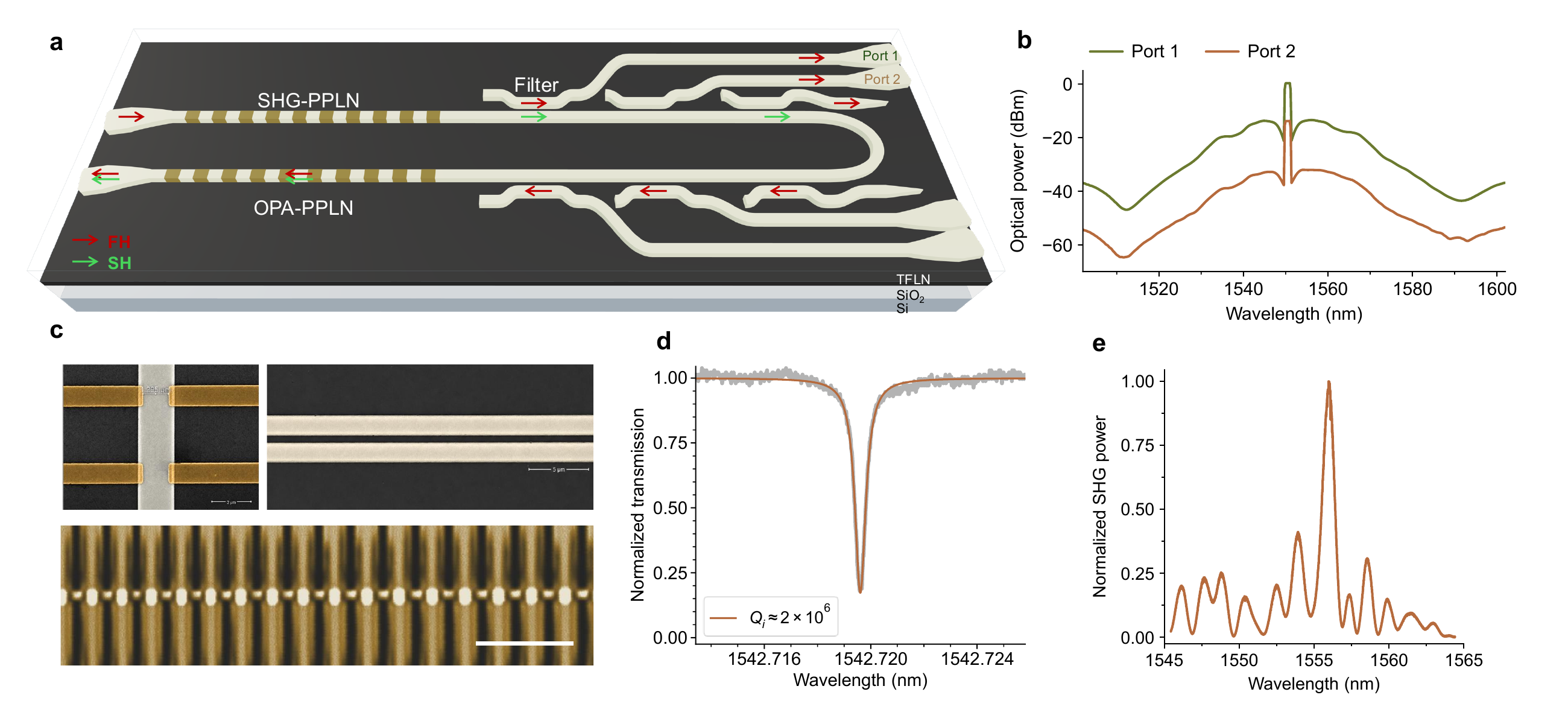}
\caption{
\textbf{Integrated traveling-wave squeezed-light circuit.}
\textbf{a,} Nanophotonic circuit integrating sidewall-poled nonlinear regions, wavelength-selective couplers (filters), and angled tapered fiber-to-chip couplers. Continuous-wave FH
light near $1550$~nm is frequency doubled in SHG-PPLN. Cascaded
filters separate the generated SH
from the residual FH and route it to OPA-PPLN
for squeezed-vacuum generation.
\textbf{b,} Optical spectra measured at Port~1 (olive) and Port~2
(copper), showing high extinction of FH.
\textbf{c,} False-colored SEM image of precisely aligned sidewall-poling electrode
geometry (upper left), well-separated directional couplers (upper right), and second harmonic microscope image of adaptively poled domains (lower).
\textbf{d,} Representative resonator transmission
(grey) and fit (copper), yielding an intrinsic quality factor
$Q_{\mathrm{i}}\simeq2\times10^{6}$.
\textbf{e,} Normalized SHG power as a function of FH wavelength,
showing the QPM response of a periodically poled waveguide. PPLN, periodically poled lithium niobate; QPM, quasi-phase matching.
}

\label{fig:integrated_squeezer}
    \label{fig:circuit}
\end{figure}
Fig.~\ref{fig:circuit}a illustrates the integrated traveling-wave circuit. It comprises two 1.9-cm-long periodically poled sections, designated SHG-PPLN and OPA-PPLN, connected by a wavelength-selective routing network. A CW FH field near 1550~nm enters through an angled adiabatic taper and is frequency-doubled in SHG-PPLN. Cascaded couplers divert residual FH light towards auxiliary ports and transmit the generated SH pump near 775~nm to OPA-PPLN. Degenerate downconversion in OPA-PPLN generates a squeezed field centered at the original telecom wavelength. The angled tapers are designed to reduce parasitic facet reflections.

The wavelength-selective couplers use a fast quasi-adiabatic design approach~\cite{kwolek2026ultra}. Details on the designs are provided in the Supplementary Information, Section 2. The Port-resolved spectra show more than 18~dB of FH rejection between the measured output channels, labeled Port 1 and Port 2 (Fig.~\ref{fig:circuit}b), allowing for high extinction of residual FH after the cascaded network.
Residual FH extinction is critical because it can seed the OPA and introduce a coherent displacement and technical noise into the squeezed field.
We fabricate both nonlinear sections by etching the waveguides before domain inversion using sidewall electrodes~\cite{tripathi2026}. We locally adjust poling periods based on post-etch thickness measurements to reduce longitudinal phase mismatch.

Fig.~\ref{fig:circuit}c shows a false-colored scanning electron microscopy (SEM) image of the sidewall-electrode geometry, the closely spaced waveguides in the coupling region, and a SH microscope image of the periodically poled domains, confirming a uniform duty cycle and poling depth. A representative resonator yields an intrinsic quality factor of approximately $2\times10^6$ (Fig.~\ref{fig:circuit}d), and the measured SHG spectrum exhibits a dominant phase-matching peak due to  adaptive poling approach (Fig.~\ref{fig:circuit}e). The two nonlinear sections operate without resonant enhancement; their simultaneous phase matching, rather than cavity alignment, sets the optimal operating wavelength of the cascaded circuit.

\subsection*{Broadband squeezed-light generation and measurement}
\begin{figure*}
    \centering
    \includegraphics[width=1\textwidth]{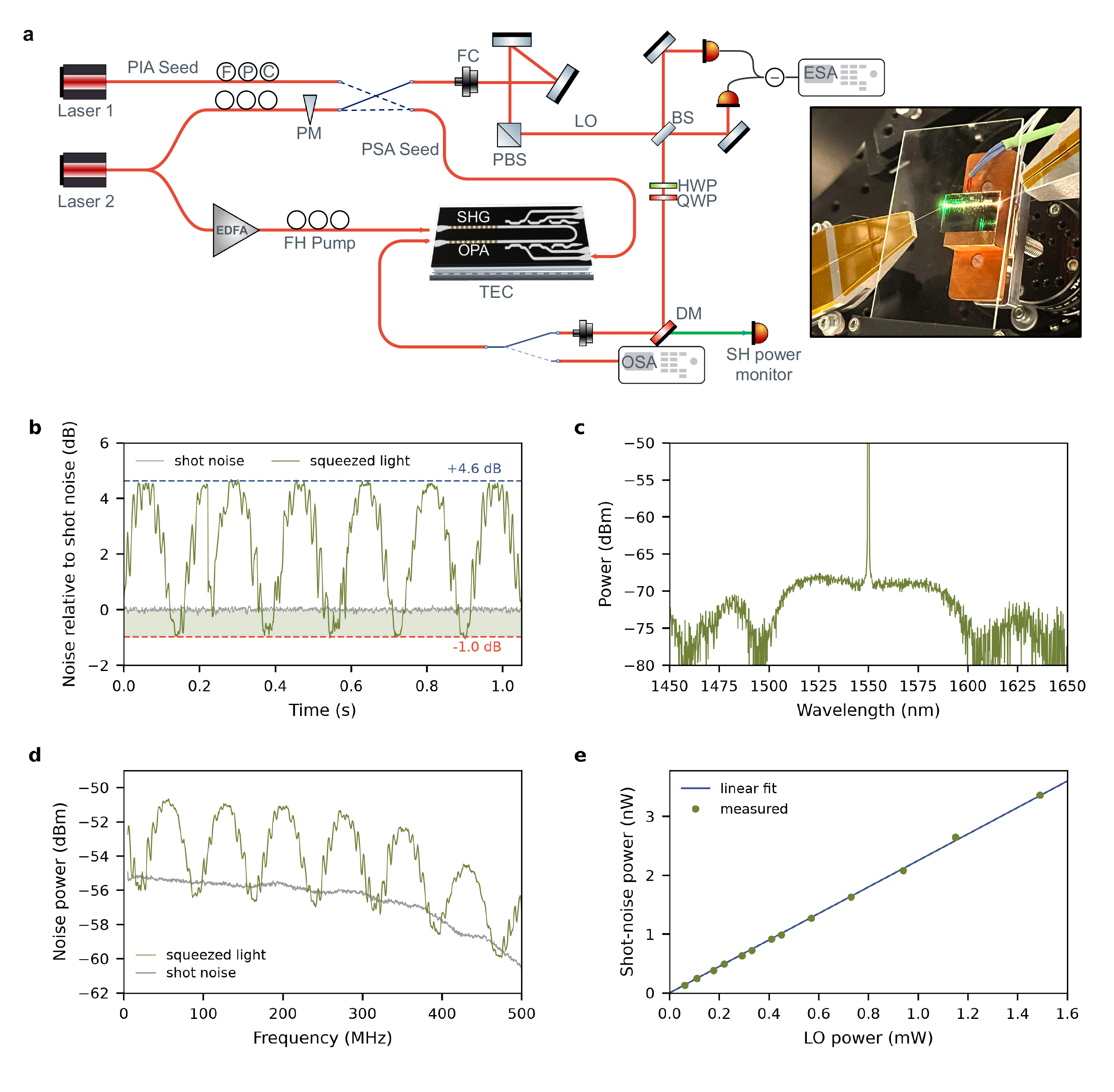}
   \caption{\textbf{Homodyne measurements and optical parametric spectrum.}
\textbf{a,} Optical setup for quadrature-noise and coherent-gain measurements. \textbf{b,} Phase-scanned noise relative to the shot-noise reference at 100~MHz, with 2.4~MHz RBW and 150~Hz VBW. The displayed extrema are -1.0 and +4.6~dB. \textbf{c,} Optical parametric generation spectrum exceeding 10 THz 3-dB bandwidth; the narrow central feature contains residual FH light. \textbf{d,} Frequency-domain quadrature-noise measurement demonstrating
squeezing over a measurement bandwidth of approximately $500~\mathrm{MHz}$. \textbf{e,} Shot-noise calibration showing measured noise power versus LO power, with a linear fit, using the settings in \textbf{b}. EDFA, erbium-doped fiber amplifier; FPC, fiber polarization controller; PM, phase modulator; FC, fiber collimator; PBS, polarizing beam splitter; BS, beam splitter; HWP/QWP, half-/quarter-wave plate; DM, dichroic mirror; TEC, thermoelectric controller; OSA/ESA, optical/electrical spectrum analyzer.}

    \label{fig:squeezing}
\end{figure*}

We next operate the circuit as a squeezed-light source using the experimental setup shown in Fig.~\ref{fig:squeezing}a. We split light from Laser~2 into two paths: one is phase-modulated and serves as the local oscillator (LO) for balanced homodyne detection, while the other is amplified by an erbium-doped fiber amplifier (EDFA) to provide the FH pump. On-chip, the FH field is frequency-doubled in SHG-PPLN, generating an SH pump that drives the squeezing interaction in OPA-PPLN. The output squeezed field is collected with a lensed fiber, filtered to remove the residual SH, polarization-matched to the LO, and measured with an off-chip balanced homodyne detector.

Continuously scanning the local-oscillator phase samples successive quadratures, producing the alternating squeezed and anti-squeezed noise levels shown in Fig.~\ref{fig:squeezing}b. Relative to the independently measured shot-noise reference, normalized to $0~\mathrm{dB}$, we directly observe $0.98\pm 0.06 ~\mathrm{dB}$ of quadrature squeezing and $4.64\pm 0.06~\mathrm{dB}$ of anti-squeezing, where the uncertainty is the standard deviation of the shot noise trace.

The traveling-wave architecture supports broadband parametric interactions without a nonlinear-cavity linewidth constraint. The optical parametric generation spectrum extends over more than 10~THz (Fig.~\ref{fig:squeezing}c), indicating a broad phase-matching window. Complementary frequency-domain homodyne measurements show repeated sub-shot-noise excursions across the accessible analysis-frequency range, extending to approximately $500~\mathrm{MHz}$ (Fig.~\ref{fig:squeezing}d). The upper measurement frequency is limited by the detection system. The shot-noise calibration exhibits the expected linear dependence on LO power (Fig.~\ref{fig:squeezing}e). These results represent the highest measured squeezing and anti-squeezing for an integrated circuit employing CW-pump generation and routing in the TFLN platform.

\begin{figure*}[t]
    \centering
    \includegraphics[width=\textwidth]{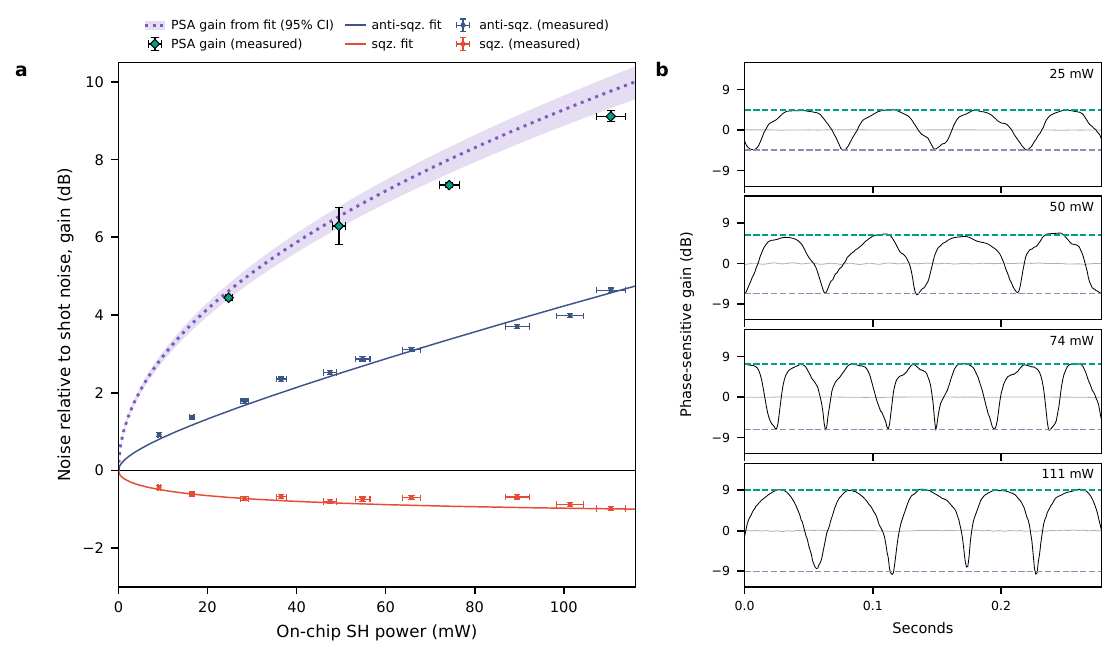}
       \caption{
    \textbf{Power-dependent quantum noise and coherent phase-sensitive gain.}
    \textbf{a}, Measured squeezing and anti-squeezing (points) versus on-chip
    SH power, with the loss model fit (solid lines), the
    inferred on-chip PSA gain (dotted lines, shaded
    $95\%$ confidence intervals) and the measured PSA gain (diamonds).
    The model uses the independently measured total measurement efficiency of $23.6\%$.
    \textbf{b}, Phase-sensitive amplification of a coherent seed relative to
    the seed without pump (grey) at $25~\mathrm{mW}$, $50~\mathrm{mW}$, $74~\mathrm{mW}$ and $111~\mathrm{mW}$ of on-chip SH power. Dashed lines indicate extracted amplification and deamplification.}
  \label{fig:inference}
\end{figure*}

\subsection*{On-chip squeezing and parametric gain: Modeling and inference}

The directly observed squeezing with an off-chip homodyne detector is reduced by optical loss in the measurement chain and squeezer-PPLN through vacuum noise contamination~\cite{nehra2022few, vahlbruch2016, Andersen2016}. To infer on-chip squeezing, we use a measurement model constrained by independently calibrated overall detection efficiency and propagation loss in the squeezer. We rigorously characterize them separately. For chip-to-fiber losses, we employ nonlinear bidirectional measurements to resolve the asymmetric
transmission of the two chip-to-fiber interfaces~\cite{wu2026breaking, tripathi2026, Chen2026universal}, while
ring resonators are used to estimate the propagation loss. We estimate the propagation loss from the measured intrinsic quality
factor $Q_i \approx 2\times10^6$ (Fig.~\ref{fig:circuit}d), and
incorporate it into a distributed gain-loss model of squeezed-state generation.
The model comprises alternating sections of lossless parametric
amplification and linear attenuation, capturing the influence of loss
throughout the nonlinear interaction rather than treating it as lumped
loss after the squeezer~\cite{beaudoin2025towards, sano2024effects}.

The overall measurement efficiency is dominated by
chip-to-fiber coupling. Using bidirectional measurements for the OPA-PPLN, we estimate the chip-to-fiber coupling
$\eta_{{\mathrm{chip}}}=0.284$ (see Methods). The calibrated transmission efficiency from the lensed fiber
to the homodyne photodiodes is $\eta_{\mathrm{opt}}=0.898$.
A homodyne visibility of $98.2\%$ gives a mode-overlap efficiency
$\eta_{\mathrm{vis}}=(0.982)^2\simeq0.964$. The detector quantum efficiency is
$\eta_{\mathrm{QE}}=0.995$~\cite{lasercomponents_hqe}, and the measured
shot-noise clearance of $14.2$~dB corresponds to an
effective efficiency $\eta_{\mathrm{el}}=0.962$.
The combined measurement efficiency is therefore $\eta_{\mathrm{tot}}
=
\eta_{\mathrm{chip}}
\eta_{\mathrm{opt}}
\eta_{\mathrm{vis}}
\eta_{\mathrm{QE}}
\eta_{\mathrm{el}}
\simeq 0.236$,
equivalent to $6.27$~dB of effective power loss.
All contributions are calibrated independently of the squeezing
data and enter the reconstruction as experimentally constrained
parameters.
Fig.~\ref{fig:inference}a shows the measured squeezing and anti-squeezing at 10 SH pump powers between $9.1~\mathrm{mW}$ and $111~\mathrm{mW}$ in the squeezing waveguide, with the individual phase scans shown in the Supplementary Information, Section 1. At each power, the two levels are the means of the 12 lowest and 12 highest samples of the phase-scanned noise trace relative to the shot-noise level, and the vertical error bars are the $0.06~\mathrm{dB}$ standard deviation of the shot-noise trace. We obtain the on-chip SH power from the residual SH power monitored after the chip, corrected for the calibrated SH output loss. The horizontal error bars show the $0.13~\mathrm{dB}$ uncertainty of this calibration.

As expected, the anti-squeezing and squeezing increase monotonically with pump power. The solid curves show the measurement model fitted to both data sets, with $\eta_{\mathrm{tot}}$ held at its independently measured value and a squeezing parameter $r=\sqrt{\kappa P_{\mathrm{SH}}}$, which yields an effective conversion coefficient $\kappa=1143~\%\,\mathrm{W}^{-1}$. In the model, we used a distributed loss model for propagation loss inside OPA-PPLN and a lumped loss model for the loss after that (see Methods). Using the measured squeezed and anti-squeezed quadratures together with these
independently determined parameters, with the parametric gain as the only free parameter, we extract a parametric gain of $9.8~[9.3, 10.2]~\mathrm{dB}$ at the highest pump power, where the brackets give the $95\%$ confidence interval.
The corresponding generated state exhibits inferred squeezing of $8.7~[8.3, 9.1]~\mathrm{dB}$ and inferred anti-squeezing of $9.5~[9.1, 9.9]~\mathrm{dB}$. For a single-mode Gaussian state, these central variances imply a purity $\mu=(V_-V_+)^{-1/2}\simeq0.91$, where $V_\pm$ are normalized to vacuum noise.

We used an independent measurement of the PSA gain as a consistency check on the estimated PSA gain from the fit with squeezing and anti-squeezing data, shown by the purple dotted line in Fig.~\ref{fig:inference}a. For PSA gain measurements, we route the phase-modulated local oscillator as the signal and couple it through the filter port (Fig.~\ref{fig:squeezing}a).
Fig.~\ref{fig:inference}b shows the measured gain at various pump powers, with symmetric repeated cycles of amplification and deamplification. At the maximum SH power of 111~mW, the measured amplification ($G_{+}$) and deamplification ($G_{-}$) are $9.11\pm0.14$~dB and $-9.11\pm0.72$~dB, respectively (Fig.~\ref{fig:inference}b). Uncertainties are the standard deviations across the extracted maxima and minima, respectively. We obtain $G_+G_-=1.00\pm0.18$ at this operating point. The symmetric amplification and deamplification indicate coherent transfer in the phase-sensitive amplification process and negligible noise contributions from unwanted parametric interactions in our nonlinear devices~\cite{caves1982}.

The measured PSA gain agrees well with the parametric gain $9.8~[9.3, 10.2]~\mathrm{dB}$ extracted from the independently constrained quantum-noise model at maximum pump power. The small discrepancy between the independently measured PSA gain and the gain extracted from the quantum-noise fit could arise from residual FH leakage between the SHG-PPLN and OPA-PPLN sections. Although the cascaded wavelength-selective filters strongly suppress the FH pump in our circuit, their finite extinction allows a weak field to seed the OPA. Any excess amplitude or phase noise carried by this field at the measurement sidebands is transformed in the OPA-PPLN. In particular, noise projected onto the amplified quadrature can increase the measured anti-squeezing. A model assuming a vacuum input may attribute this additional variance to higher parametric gain, biasing the fitted gain upward. This technical-noise contribution is not explicitly included in the present analysis and will be a subject of future study. More importantly, this noise is not a fundamental limit of the integrated circuit. Appropriately designed cavity filtering of the FH pump before the chip could suppress excess laser noise over the relevant measurement band.

We note that this noise mechanism is distinct from the effect of a coherent displacement alone, which does not change the quadrature covariance in the ideal undepleted-pump limit. Residual coherent light reaching the homodyne detector contributes an additional noise term by coupling to the quantum fluctuations of the LO. For an ideally balanced detector with a shot-noise-limited LO,  the linearized measurement model gives
\begin{equation}
 V_{\mathrm{meas}}({\theta,\Omega})
    \simeq
    1-\eta_{\mathrm{tot}}+\eta_{\mathrm{tot}} V_\mathrm{On-chip}({\theta, \Omega})+\epsilon.
\end{equation}
Variances are normalized to the LO-only shot-noise reference, $\eta_\mathrm{tot}$ is the overall detection efficiency, and $\epsilon={P_{\mathrm{leakage}}}/{P_{\mathrm{LO}}}$, along with $P_{\mathrm{leakage}}$ and $P_{\mathrm{LO}}$, are the coherent leakage and LO powers, respectively, at the homodyne beamsplitter. $V_\mathrm{On-chip}({\theta, \Omega})$ includes quadrature noise generated after OPA-PPLN at phase $\theta$ and analysis frequency $\Omega$. As a result, $\epsilon$ describes the additional readout noise contribution (see Methods). We measure FH leakage and LO powers of 6.4~$\mu$W and approximately 1.25~mW, respectively, yielding $\epsilon\simeq5.1\times10^{-3}$. At the observed squeezing level,
this corresponds to a small penalty of approximately
$0.03~\mathrm{dB}$.
These leakage-related effects do not impose an intrinsic limit on the circuit performance. Improved FH rejection between the nonlinear stages would reduce both technical-noise contamination and the coherent-leakage readout contribution, while cavity filtering of the FH input could suppress excess laser noise over the measurement band. Increasing the LO power within the detector's linear operating range would further reduce the relative readout contribution $\epsilon$.

To assess the squeezing supported by the circuit independently of the quantum-noise fit, we combine the measured PSA gain of $9.11~\mathrm{dB}$ with the independently characterized propagation loss in a distributed gain--loss model of the $1.9$-cm-long OPA-PPLN section (see Methods). Assuming a vacuum input, our model predicts on-chip squeezing of $8.2~[8.1,8.3]~\mathrm{dB}$ and anti-squeezing of $8.9~[8.7,9.0]~\mathrm{dB}$. These results enable non-Gaussian state engineering for bosonic codes~\cite{larsen2025}, Gaussian boson sampling~\cite{madsen2022}, and fault-tolerant universal quantum computing on the TFLN platform~\cite{Bourassa2021Blueprint}.

\begin{figure}
    \centering
    \includegraphics[width=\textwidth]{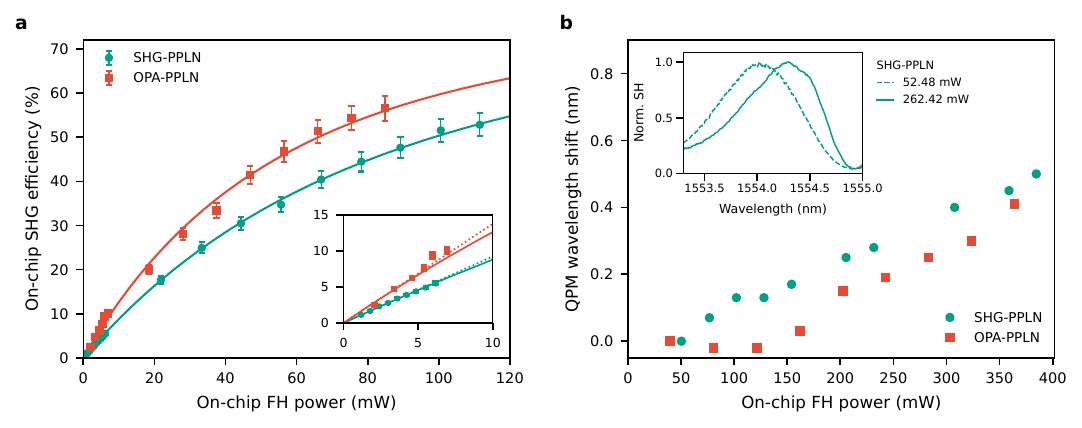}
\caption{
\textbf{Nonlinear conversion and phase-matching constraints in
cascaded SHG--OPA circuits.}
\textbf{a,} On-chip SHG conversion efficiency of SHG-PPLN
 and OPA-PPLN  as a function
of on-chip FH pump power. Solid curves are fits including pump
depletion.
Inset: low-power measurements with linear fits (dotted).
\textbf{b,} Relative shift of the QPM wavelength from its
low-power value for both PPLNs. Inset: normalized SHG
phase-matching peaks of SHG-PPLN at on-chip FH pump powers
of $52.48$~mW (dashed) and $262.42$~mW (solid), showing the
power-dependent redshift. The two sections require simultaneous phase matching at the circuit operating wavelength.}

\label{fig:thermal}
\end{figure}

\subsection*{Phase matching in the cascaded circuit}

The nonlinear response of each PPLN exceeds the response at their shared operating point. Independent characterization gives SHG coefficients of $1260~\%\,\mathrm{W}^{-1}$ for SHG-PPLN and $1878~\%\,\mathrm{W}^{-1}$ for OPA-PPLN, extracted from conversion measurements extending into pump depletion (Fig.~\ref{fig:thermal}a). However, the effective coefficient $1143~\%\,\mathrm{W}^{-1}$ obtained from the cascaded noise fit is approximately 61\% of the independently measured OPA-PPLN coefficient (Fig.~\ref{fig:inference}). Two observations help explain this reduced effective response. First,
despite adaptive poling based on post-etch ellipsometry, the optimal
QPM wavelengths of the two sections retain a small offset.
Global temperature tuning therefore selects a compromise
between maximum SH generation and optimal phase matching in the
squeezer. Second, both sections exhibit a redshift of their QPM
wavelength with increasing on-chip FH pump power
(Fig.~\ref{fig:thermal}\textbf{b}), consistent with a thermo-optic
contribution from local optical heating. The inset compares the SHG-PPLN phase-matching peaks at low and high FH pump powers, highlighting the power-dependent redshift. The joint operating point
thus depends on pump power as well as the static wavelength offset.

Two complementary strategies could improve simultaneous operation of the nonlinear stages. Dispersion engineering combined with adiabatically chirped poling could broaden the SHG-PPLN acceptance bandwidth~\cite{yanagimoto2026programmable}, reducing sensitivity to the wavelength offset between the sections. Any accompanying reduction in SHG conversion efficiency could be offset by increasing the available on-chip FH power through improved input coupling. Alternatively, independent thermo-optic tuning could align the two QPM responses and compensate for their power-dependent drift. In the present device, a local heater on OPA-PPLN could shift its QPM wavelength towards that of SHG-PPLN, allowing both stages to operate closer to their individual optima. Reported microheater tuning ranges exceeding $15~\mathrm{nm}$ in TFLN waveguides exceed the residual offset observed here~\cite{Li2024}.

At our generated SH pump power, recovering the independently measured OPA-PPLN coefficient is projected to increase the PSA gain to $12~\mathrm{dB}$. Further improvement is possible by reducing the FH input-coupling loss, which currently limits the SH power available to drive the OPA. Our devices typically exhibit fiber-to-chip coupling losses of $\sim 5~\mathrm{dB}$, whereas losses approaching $1~\mathrm{dB}$ have been reported in TFLN waveguides~\cite{shi2025squeezed,he2019low,chen2023ultrabroadband}. Assuming a $1~\mathrm{dB}$ FH input-coupling loss and independent thermal optimization of both nonlinear sections, the increased available SH power is projected to enable PSA gains exceeding $20~\mathrm{dB}$ at the present launched FH pump power. We will pursue local heaters and more efficient couplers in future devices.

\subsection*{Conclusions and outlook}
We have demonstrated a traveling-wave quantum photonic circuit in
sidewall-poled TFLN that integrates pump generation, wavelength-selective routing,
and squeezed-vacuum generation. A continuous-wave telecom input is
frequency-doubled on-chip, and the resulting SH field
is routed to a second nonlinear waveguide that generates squeezed
vacuum. We directly observe $0.98\pm0.06$~dB of squeezing and
$4.64\pm0.06$~dB of anti-squeezing, with quantum-noise suppression
detected at analysis frequencies approaching $500~\mathrm{MHz}$. The observed squeezing is limited primarily by $\sim76\%$
effective loss between generation and detection. Independent
calibrations of chip-to-fiber coupling, propagation loss in the squeezer, and overall homodyne detection efficiency constrain the optical-loss budget without fitting an unconstrained detection efficiency to the squeezing data. A model incorporating distributed loss in the squeezer during generation yields inferred on-chip squeezing of
$8.7~[8.3,\,9.1]$~dB and anti-squeezing of
$9.5~[9.1,\,9.9]$~dB, with $95\%$ confidence intervals.
The extracted parametric gain agrees with the
classical phase-sensitive gain independently measured at $9.11$~dB with near-symmetric amplification, highlighting the low loss and absence of unwanted parametric interactions in our devices.
Independent thermal tuning could compensate for static wavelength offsets
and power-induced spectral shifts, while improved couplers would enable
higher FH pump powers for SH generation. Together, these improvements
could enable phase-sensitive gains exceeding $20~\mathrm{dB}$ in our circuit.

Optical parametric generation and non-degenerate gain measurements
establish a parametric interaction bandwidth exceeding
$10~\mathrm{THz}$, providing a resource for multiplexed quantum
photonic operations by enabling parallel
spectral channels for multimode entanglement generation and
processing~\cite{chen2014experimental,roslund2014wavelength,eldan2026multiplexed}.
With suitable temporal-mode control and broadband readout, it could
also enable shorter squeezed temporal modes, higher clock rates, and
shorter optical delays in time-multiplexed cluster-state
architectures~\cite{larsen2019,asavanant2019,asavanant2022}.

More broadly, on-chip pump generation offers a practical strategy
for supplying arrays of quantum nonlinear elements. A common telecom
field could be distributed across a circuit and frequency doubled
locally near each squeezing stage, reducing the extent of
short-wavelength pump routing. Combining this architecture with
low-loss interferometers, electro-optic control, and integrated
detection could support circuits that generate, process, and measure
continuous-variable quantum states on a nanophotonic platform.

\section*{Methods}

\subsection*{Device fabrication and sidewall poling}
We fabricate the devices on a $500$-nm-thick, MgO-doped, x-cut TFLN
wafer (NanoLN) using an etch-before-sidewall-poling process. Dry etching defines
waveguides designed for quasi-single-mode operation at FH wavelengths,
with a top width of $\sim1.5~\mu$m, an etch depth of
 $\sim200$~nm and a sidewall angle of $65^\circ$.
Post-etch ellipsometry determines the local film
thicknesses used to calculate adaptive poling periods that compensate
for phase mismatch due to nonuniformity. Periodic ferroelectric domain
inversion is then induced using sidewall electrodes patterned over a
$100$-nm-thick conformal $\mathrm{SiO}_2$ layer. The electrode geometry,
shown in Fig.~\ref{fig:circuit}\textbf{c}, has a nominal poling period
of approximately $3.8~\mu$m and an electrode gap of $1.4~\mu$m.
After poling, we remove the electrodes and clean the devices before
optical characterization. Detailed cleaning, lithography, etching, and
poling procedures are described in our earlier work in Ref.~\cite{tripathi2026}.

\subsection*{Bidirectional loss characterization}
\begin{figure}
    \centering
    \includegraphics[width=1\linewidth]{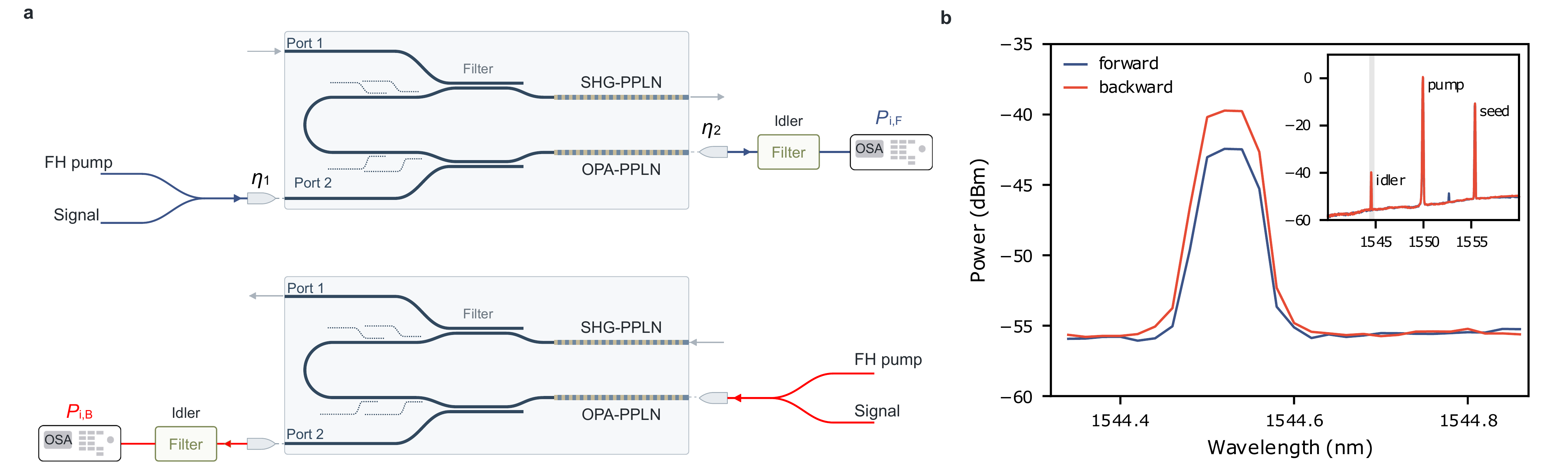}
    \caption{\textbf{Bidirectional facet-loss measurement.} \textbf{a}, Forward configuration, with the FH pump and signal coupled through Port~2  on the WDM side ($\eta_1$) and the idler $P_{i,F}$ collected through the far facet ($\eta_2$), and backward configuration with the directions reversed ($P_{i,B}$). \textbf{b}, Idler spectra of OPA-PPLN in the two directions, with the full spectra in the inset.}
    \label{fig:bi_dir}
\end{figure}

Quantifying the on-chip squeezed state requires independently measuring the optical loss between the squeezer and the homodyne detector. However, a standard transmission measurement of a PPLN only gives the total transmission $T=\eta_1\eta_2\,10^{-\alpha L/10}$, where $\alpha L$ is the waveguide propagation loss. Here, $\eta_1$ is the coupling efficiency on the wavelength-selective coupler side, and $\eta_2$ is that on the other side. To avoid this issue, we used bidirectional cascaded SHG–NOPA measurements~\cite{tripathi2026} to determine facet-specific coupling efficiencies (Fig.~\ref{fig:bi_dir}a).

An FH pump at $\omega$ generates a SH field within the selected periodically poled waveguide, which then parametrically amplifies a weak, detuned signal at $\omega_s$ and generates an idler at $\omega_i$.
In the low-gain regime, the idler power scales quadratically with the coupled FH pump power. For equal incident pump and signal powers in both directions,
\begin{equation}
\frac{P_{i,\mathrm{F}}}{P_{i,\mathrm{B}}}
\approx
\left(\frac{\eta_1}{\eta_2}\right)^2,
\label{eq}
\end{equation}

where $P_{i,\mathrm{F}}$ and $P_{i,\mathrm{B}}$ denote the detected idler powers for excitation from the filter side (facet 1, forward pass) and the opposite side (facet 2, backward pass), respectively. The efficiencies $\eta_1$ and $\eta_2$ remain assigned to their physical interfaces when propagation is reversed. The square root of this ratio determines $\eta_1/\eta_2$, while the measured transmission $T$, corrected for the propagation loss independently determined from resonator measurements, constrains $\eta_1\eta_2$. Together, these quantities determine the individual coupling efficiencies~\cite{tripathi2026}.

We determine the coupling efficiencies by jointly fitting the
forward and backward idler powers measured at three pump powers
to the full cascaded SHG–NOPA model, constrained by the independently
determined product $\eta_1\eta_2$. In the low-conversion, low-gain
limit, this model recovers Eq.~\eqref{eq}. For OPA-PPLN, the fit
yields $\eta_1=0.229$ and $\eta_2=0.284$, corresponding to coupling
losses of $6.40\pm0.14~\mathrm{dB}$ and
$5.46\pm0.14~\mathrm{dB}$, respectively. The corresponding idler
measurements are shown in Fig.~\ref{fig:bi_dir}b. Because the
squeezed field exits through facet~2, we use
$\eta_{\mathrm{chip}}=\eta_2=0.284$ when calculating the effective
homodyne detection efficiency in the main text.

\subsection*{Distributed gain-loss model and inference}
We model squeezed-vacuum generation, assuming uniformly distributed parametric gain and propagation loss along the nonlinear waveguide. We normalize all quadrature variances to the vacuum-noise level, such that $V_{\mathrm{vac}}=1$. The intrinsic power transmission is $e^{-a}$, where $a=\alpha L\ln(10)/10$, $\alpha$ is the propagation loss in $\mathrm{dB/cm}$, and $L$ is the squeezer length. We parameterize the nonlinear interaction by $r=\sqrt{\kappa P_{\mathrm{SH}}}$, where $P_{\mathrm{SH}}$ is the on-chip second-harmonic pump power and $\kappa$ is an effective gain coefficient. For a vacuum input, the distributed-loss model gives the anti-squeezed and squeezed quadrature variances at the waveguide output~\cite{beaudoin2025towards, sano2024effects}:
\begin{align}
V^{\mathrm{asq}}_\mathrm{On-chip} &= \frac{2r}{2r-a}e^{2r-a} - \frac{a}{2r-a},
\label{eq:Vanti}\\
V^{\mathrm{sq}}_\mathrm{On-chip} &= \frac{a}{2r+a}
   + \Bigl(1-\frac{a}{2r+a}\Bigr)e^{-(2r+a)} .
\label{eq:Vsqz}
\end{align}
Here, $V^{\mathrm{asq}}_\mathrm{On-chip}$ and $V^{\mathrm{sq}}_\mathrm{On-chip}$  denote on-chip anti-squeezing and squeezing, respectively. These expressions account for vacuum noise coupled into the propagating field throughout the nonlinear interaction. In the lossless limit ($a=0$), these expressions recover the expected
quadrature variances for an ideal squeezed vacuum state, with squeezing
and anti-squeezing given by $e^{-2r}$ and $e^{2r}$, respectively.

We account for optical losses downstream of the squeezer and imperfect
detection through a lumped measurement efficiency $\eta_{\mathrm{tot}}$,
yielding the measured quadrature variances

\begin{align}
V^{\mathrm{asq}}_\mathrm{meas} &= \eta_{\mathrm{tot}}V^{\mathrm{asq}}_\mathrm{On-chip}+1-\eta_{\mathrm{tot}},
\label{eq:Vanti_meas}\\
V^{\mathrm{sq}}_\mathrm{meas} &= \eta_{\mathrm{tot}}V^{\mathrm{sq}}_\mathrm{On-chip}+1-\eta_{\mathrm{tot}}.
\label{eq:Vsqz_meas}
\end{align}
Here, $V^{\mathrm{asq}}_\mathrm{meas}$ and $V^{\mathrm{sq}}_\mathrm{meas}$ correspond to measurable anti-squeezing and squeezing, respectively. We jointly fit the measured squeezing and anti-squeezing as functions of pump power, with $\kappa$ as the only free parameter (Fig.~\ref{fig:inference}). We fix the propagation loss, interaction length, and downstream measurement efficiency to independently characterized values.

\subsection*{Residual FH leakage in homodyne detection}
\begin{figure}
    \centering
    \includegraphics[width=1\linewidth]{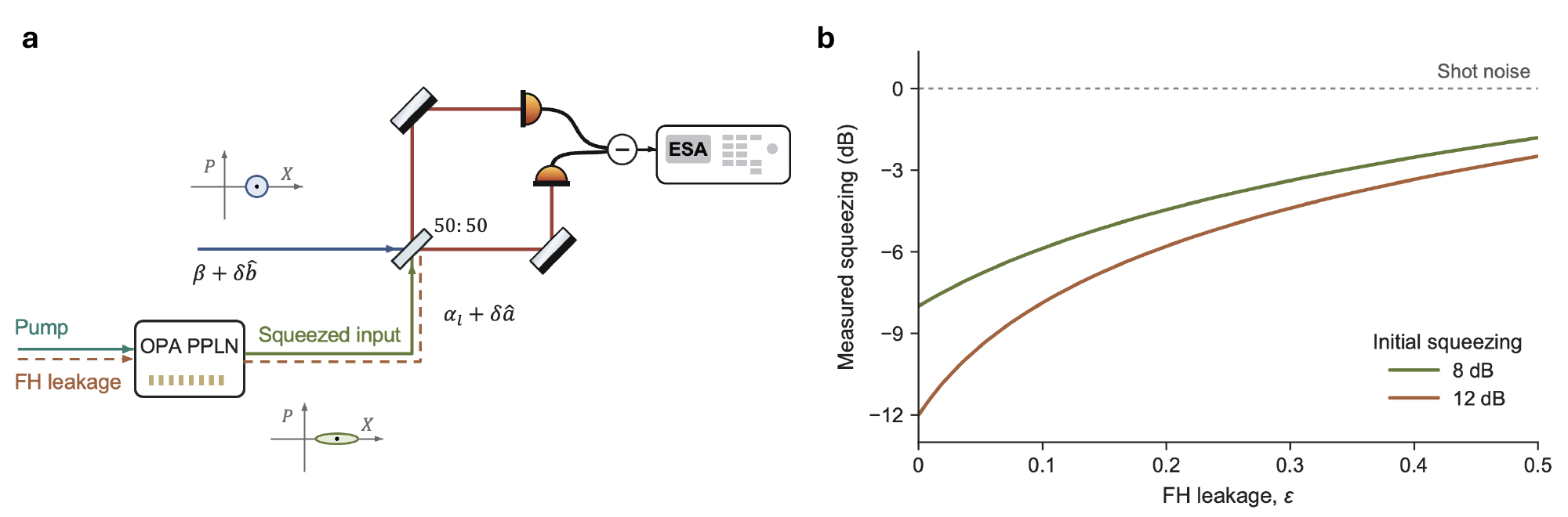}
    \caption{\textbf{Effect of FH leakage on measured squeezing.}
\textbf{a,} Residual FH light (dashed copper)
seeds the OPA, displacing the squeezed output
by a coherent amplitude \(\alpha_l\). The displaced squeezed state interferes with the LO at \(50{:}50\) beam splitter, followed by the photodetection.
\textbf{b,} Calculated minimum homodyne noise for leakage-free initial squeezing
of \(8\,\mathrm{dB}\) (olive) and \(12\,\mathrm{dB}\) (copper). In the
linearized model, beating between the leaked field and LO fluctuations adds
a variance \(\epsilon = |\alpha_l|^2/|\beta|^2\). The grey dashed line denotes
the LO-only shot-noise reference.}
    \label{fig:leakage}
\end{figure}

In the integrated SHG--OPA architecture, incomplete
rejection of the fundamental pump can introduce a
coherent amplitude into the nominally squeezed-vacuum
mode, displacing the generated
squeezed state (Fig.~\ref{fig:leakage}a). Technical
noise carried by this field can also contribute to the measured
quadrature noise and depends on the pump-laser noise spectrum. Although
filtering can suppress technical noise within the measurement band,
a residual coherent field produces an additional quantum-noise
contribution even for shot-noise-limited inputs.

To quantify this contribution, we write the fields at the inputs of the homodyne beam splitter $\hat{a}_{\mathrm{s}}=\alpha_l+\delta\hat{a}$ and  $\hat{a}_{\mathrm{LO}}=\beta+\delta\hat{b}$. We define the leakage power coefficient as $\epsilon = |\alpha_l|^2/|\beta|^2 = P_{\mathrm{leakage}}/P_{\mathrm{LO}}$.
Here \(\alpha_l\) and \(\beta\) are the coherent amplitudes of the
residual FH field and LO, respectively, while
operators \(\delta\hat{a}\) and \(\delta\hat{b}\) describe their
fluctuations. For an ideal \(50{:}50\) beam splitter, the difference photocurrent is
\begin{equation}
\hat{i}_{-}\propto
\hat{c}_{+}^{\dagger}\hat{c}_{+}
-\hat{c}_{-}^{\dagger}\hat{c}_{-}
=
\hat{a}_{\mathrm{LO}}^{\dagger}\hat{a}_{\mathrm{s}}
+\hat{a}_{\mathrm{s}}^{\dagger}\hat{a}_{\mathrm{LO}}.
\label{eq:leakage_difference_current}
\end{equation}
For coincident LO and leakage carrier frequencies, their mean
interference contributes at DC. At an analysis frequency \(\Omega\),
linearizing Eq.~\eqref{eq:leakage_difference_current} in the
fluctuations gives

\begin{equation}
\delta\hat{i}_{-}(\Omega)\propto
|\beta|\left[
\delta\hat{X}_{\mathrm{s}}(\theta,\Omega)
+\sqrt{\epsilon}\,
\delta\hat{X}_{\mathrm{LO}}(\phi,\Omega)
\right],
\label{eq:leakage_ac_current}
\end{equation}
where $\theta=\arg(\beta)$ and $\phi=\arg(\alpha_l)$ are defined relative
to a common optical phase reference. The LO probes the signal
quadrature at angle $\theta$, while the coherent leakage probes the
LO quadrature at angle $\phi$. For a shot-noise-limited LO with fluctuations uncorrelated with the
signal, the two contributions add in noise power~\cite{svanberg2026noise}.
Normalizing the difference-photocurrent noise spectrum to the shot
noise measured at the same LO power with the signal port blocked gives
\begin{equation}
V_{\mathrm{meas}}(\theta,\Omega)
=
V_{\mathrm{s}}(\theta,\Omega)+\epsilon,
\label{eq:leakage_variance}
\end{equation}
where $V_{\mathrm{s}}$ is the signal-quadrature noise spectrum at the
homodyne input. Figure~\ref{fig:leakage}\textbf{b} shows the calculated minimum homodyne
noise as a function of the FH leakage-to-LO power ratio \(\epsilon\).
For a quadrature squeezed \(S_0\) decibels, the minimum variance after including the additive leakage is
\begin{equation}
V_{\mathrm{meas,min}}^{(\mathrm{dB})}
=
10\log_{10}\!\left(10^{-S_0/10}+\epsilon\right).
\label{eq:leakage_squeezing_db}
\end{equation}
In our experiments, at the homodyne beam splitter, the residual FH power
(\(6.4~\mu\mathrm{W}\)) was \(22.9~\mathrm{dB}\) below the LO power
(\(1.25~\mathrm{mW}\)), giving \(\epsilon\simeq5.1\times10^{-3}\).
At this ratio, the predicted squeezing penalty increases from
\(0.14~\mathrm{dB}\) for \(8~\mathrm{dB}\) leakage-free squeezing
to \(0.34~\mathrm{dB}\) for \(12~\mathrm{dB}\), because the same added
noise accounts for a larger fraction of the smaller quadrature variance.
\subsection*{Phase-insensitive gain measurements}

\begin{figure}
    \centering
    \includegraphics[width=0.95\linewidth]{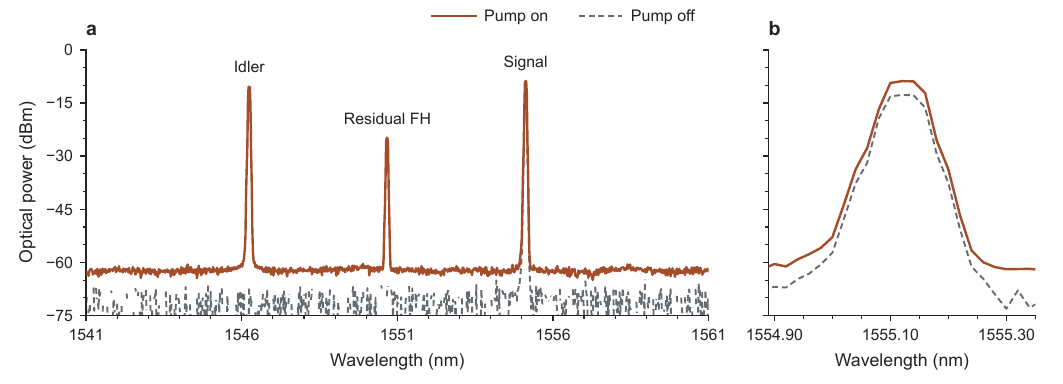}
\caption{\textbf{Phase-insensitive amplification in the integrated SHG--OPA circuit.} \textbf{a,} Output spectra for a signal seeded at
$1555.12~\mathrm{nm}$ with the pump on (solid copper) and off
(dashed grey). With the pump on, a conjugate idler appears at
$1546.24~\mathrm{nm}$, and the residual FH
is at $1550.68~\mathrm{nm}$. \textbf{b,} Zoomed-in
seeded signal, whose power increases from $-12.71$ to
$-8.81~\mathrm{dBm}$, yielding a measured phase-insensitive gain
of $3.90~\mathrm{dB}$.}
    \label{fig:pia}
\end{figure}

To independently benchmark the parametric interaction strength in the OPA-PPLN, we measured phase-insensitive amplification (PIA).  We injected a coherent signal at
$1555.12~\mathrm{nm}$ and left the conjugate idler unseeded, so the
gain was insensitive to fluctuations in the relative phase between
the seed and pump. We obtained the gain from the ratio of the signal
powers with the SH pump on and off. With the pump on, the signal peak
increased from $-12.71$ to $-8.81~\mathrm{dBm}$ and a conjugate idler
generated at $1546.24~\mathrm{nm}$ (Fig.~\ref{fig:pia}a,b), yielding a
PIA gain of $3.9~\mathrm{dB}$. Using the lossless,
undepleted-pump OPA model, this gain corresponds to a maximum PSA gain of $8.86~\mathrm{dB}$
(see Supplementary Information, Section 4) The estimated PSA gain is close to the
$9.11~\mathrm{dB}$ measured independently by sweeping the
relative phase between a degenerate seed and the pump.
This agreement supports the conclusion that the intended three-wave
mixing dominates the gain and is consistent with a small phase-noise
penalty and weak contributions from parasitic interactions.

\subsection*{Use of AI}
During manuscript preparation, the authors used AI to assist with translation,
manuscript drafting, language refinement and the development of
data-analysis code. The authors reviewed and edited all AI-assisted
text and code and take full responsibility for the analyses,
interpretation of the results, and accuracy and integrity of the
final manuscript.

\section*{Data availability}

The data supporting the findings of this study are available from the
corresponding author upon reasonable request.

\section*{Code availability}

Code used for data analysis and statistical inference is available from the corresponding author upon reasonable request.

\section*{Acknowledgements}

This work was supported in part by the DARPA INSPIRED Program (D24AC00154-00). The views, opinions, and/or findings expressed are those of the author(s) and should not be interpreted as representing the official views or policies of the U.S. Government or any agency thereof. R.N. acknowledges support from the College of Engineering at the University of Massachusetts Amherst. The UCF contribution is partially supported by the NSF Industry--University Cooperative Research Center (IUCRC) EPICA program.

\section*{Author contributions}

K.H. designed the experiments and performed measurements and data analysis, with contributions from M.B., A.T., S.E., and R.T. R.K. performed the simulations and prepared the device layouts. P.T. and P.K. fabricated the devices under the guidance of S.F. A.T. and J.B. developed the poling, metal removal, and polishing procedures. K.H., R.N., and M.B. wrote the manuscript with input from all authors. R.N. conceived and supervised the project.

\section*{Competing interests}

The authors declare no competing interests.

\bibliography{References}

\begin{thebibliography}{10}
\expandafter\ifx\csname url\endcsname\relax
  \def\url#1{\burl{#1}}\fi
\expandafter\ifx\csname urlprefix\endcsname\relax\def\urlprefix{URL }\fi
\providecommand{\bibinfo}[2]{#2}
\providecommand{\eprint}[2][]{\url{#2}}
\providecommand{\doi}[1]{\url{https://doi.org/#1}}
\bibcommenthead

\bibitem{aasi2013}
\bibinfo{author}{Aasi, J.} \emph{et~al.}
\newblock \bibinfo{title}{Enhanced sensitivity of the {LIGO} gravitational wave
  detector by using squeezed states of light}.
\newblock \emph{\bibinfo{journal}{Nat. Photonics}}
  \textbf{\bibinfo{volume}{7}}, \bibinfo{pages}{613--619}
  (\bibinfo{year}{2013}).

\bibitem{madsen2022}
\bibinfo{author}{Madsen, L.~S.} \emph{et~al.}
\newblock \bibinfo{title}{Quantum computational advantage with a programmable
  photonic processor}.
\newblock \emph{\bibinfo{journal}{Nature}} \textbf{\bibinfo{volume}{606}},
  \bibinfo{pages}{75--81} (\bibinfo{year}{2022}).

\bibitem{liu2026gaussian}
\bibinfo{author}{Liu, H.-L.} \emph{et~al.}
\newblock \bibinfo{title}{Gaussian boson sampling with 1,024 squeezed states in
  8,176 modes}.
\newblock \emph{\bibinfo{journal}{Nature}} \textbf{\bibinfo{volume}{653}},
  \bibinfo{pages}{687--692} (\bibinfo{year}{2026}).

\bibitem{asavanant2019}
\bibinfo{author}{Asavanant, W.} \emph{et~al.}
\newblock \bibinfo{title}{Generation of time-domain-multiplexed two-dimensional
  cluster state}.
\newblock \emph{\bibinfo{journal}{Science}} \textbf{\bibinfo{volume}{366}},
  \bibinfo{pages}{373--376} (\bibinfo{year}{2019}).

\bibitem{larsen2019}
\bibinfo{author}{Larsen, M.~V.}, \bibinfo{author}{Guo, X.},
  \bibinfo{author}{Breum, C.~R.}, \bibinfo{author}{Neergaard-Nielsen, J.~S.} \&
  \bibinfo{author}{Andersen, U.~L.}
\newblock \bibinfo{title}{Deterministic generation of a two-dimensional cluster
  state}.
\newblock \emph{\bibinfo{journal}{Science}} \textbf{\bibinfo{volume}{366}},
  \bibinfo{pages}{369--372} (\bibinfo{year}{2019}).

\bibitem{larsen2025}
\bibinfo{author}{Larsen, M.~V.} \emph{et~al.}
\newblock \bibinfo{title}{Integrated photonic source of
  {Gottesman}--{Kitaev}--{Preskill} qubits}.
\newblock \emph{\bibinfo{journal}{Nature}} \textbf{\bibinfo{volume}{642}},
  \bibinfo{pages}{587--591} (\bibinfo{year}{2025}).

\bibitem{caves1982}
\bibinfo{author}{Caves, C.~M.}
\newblock \bibinfo{title}{Quantum limits on noise in linear amplifiers}.
\newblock \emph{\bibinfo{journal}{Phys. Rev. D}} \textbf{\bibinfo{volume}{26}},
  \bibinfo{pages}{1817--1839} (\bibinfo{year}{1982}).

\bibitem{vahlbruch2016}
\bibinfo{author}{Vahlbruch, H.}, \bibinfo{author}{Mehmet, M.},
  \bibinfo{author}{Danzmann, K.} \& \bibinfo{author}{Schnabel, R.}
\newblock \bibinfo{title}{Detection of 15 {dB} squeezed states of light and
  their application for the absolute calibration of photoelectric quantum
  efficiency}.
\newblock \emph{\bibinfo{journal}{Phys. Rev. Lett.}}
  \textbf{\bibinfo{volume}{117}}, \bibinfo{pages}{110801}
  (\bibinfo{year}{2016}).

\bibitem{nehra2022few}
\bibinfo{author}{Nehra, R.} \emph{et~al.}
\newblock \bibinfo{title}{Few-cycle vacuum squeezing in nanophotonics}.
\newblock \emph{\bibinfo{journal}{Science}} \textbf{\bibinfo{volume}{377}},
  \bibinfo{pages}{1333--1337} (\bibinfo{year}{2022}).

\bibitem{zhao2020near}
\bibinfo{author}{Zhao, Y.} \emph{et~al.}
\newblock \bibinfo{title}{Near-degenerate quadrature-squeezed vacuum generation
  on a silicon-nitride chip}.
\newblock \emph{\bibinfo{journal}{Physical Review Letters}}
  \textbf{\bibinfo{volume}{124}}, \bibinfo{pages}{193601}
  (\bibinfo{year}{2020}).

\bibitem{zhang2021squeezed}
\bibinfo{author}{Zhang, Y.} \emph{et~al.}
\newblock \bibinfo{title}{Squeezed light from a nanophotonic molecule}.
\newblock \emph{\bibinfo{journal}{Nature communications}}
  \textbf{\bibinfo{volume}{12}}, \bibinfo{pages}{2233} (\bibinfo{year}{2021}).

\bibitem{shen2025strong}
\bibinfo{author}{Shen, Y.} \emph{et~al.}
\newblock \bibinfo{title}{Strong nanophotonic quantum squeezing exceeding 3.5
  db in a foundry-compatible kerr microresonator}.
\newblock \emph{\bibinfo{journal}{Optica}} \textbf{\bibinfo{volume}{12}},
  \bibinfo{pages}{302--308} (\bibinfo{year}{2025}).

\bibitem{chen2026heterogeneously}
\bibinfo{author}{Chen, H.}, \bibinfo{author}{Westcott, B.},
  \bibinfo{author}{Tabatabaei, F.} \emph{et~al.}
\newblock \bibinfo{title}{Heterogeneously integrated squeezed-light generation
  and detection on a single photonic chip}.
\newblock \emph{\bibinfo{journal}{arXiv preprint arXiv:2608.13218}}
  (\bibinfo{year}{2026}).

\bibitem{liu2026squeezed}
\bibinfo{author}{Liu, S.} \emph{et~al.}
\newblock \bibinfo{title}{Squeezed-light generation in thin-film silicon
  nitride photonic integrated chips}.
\newblock \emph{\bibinfo{journal}{Advanced Photonics Nexus}}
  \textbf{\bibinfo{volume}{5}}, \bibinfo{pages}{026019} (\bibinfo{year}{2026}).

\bibitem{kashiwazaki2021fabrication}
\bibinfo{author}{Kashiwazaki, T.} \emph{et~al.}
\newblock \bibinfo{title}{Fabrication of low-loss quasi-single-mode ppln
  waveguide and its application to a modularized broadband high-level
  squeezer}.
\newblock \emph{\bibinfo{journal}{Applied Physics Letters}}
  \textbf{\bibinfo{volume}{119}}, \bibinfo{pages}{251104}
  (\bibinfo{year}{2021}).

\bibitem{hirota2026generation}
\bibinfo{author}{Hirota, K.} \emph{et~al.}
\newblock \bibinfo{title}{Generation of {10-dB} squeezed light from a broadband
  waveguide optical parametric amplifier with improved phase locking method}.
\newblock \emph{\bibinfo{journal}{Optics Express}}
  \textbf{\bibinfo{volume}{34}}, \bibinfo{pages}{7958--7966}
  (\bibinfo{year}{2026}).

\bibitem{boes2023lithium}
\bibinfo{author}{Boes, A.} \emph{et~al.}
\newblock \bibinfo{title}{Lithium niobate photonics: Unlocking the
  electromagnetic spectrum}.
\newblock \emph{\bibinfo{journal}{Science}} \textbf{\bibinfo{volume}{379}},
  \bibinfo{pages}{eabj4396} (\bibinfo{year}{2023}).

\bibitem{wang2018integrated}
\bibinfo{author}{Wang, C.} \emph{et~al.}
\newblock \bibinfo{title}{Integrated lithium niobate electro-optic modulators
  operating at cmos-compatible voltages}.
\newblock \emph{\bibinfo{journal}{Nature}} \textbf{\bibinfo{volume}{562}},
  \bibinfo{pages}{101--104} (\bibinfo{year}{2018}).

\bibitem{arab2023thin}
\bibinfo{author}{Arab~Juneghani, F.} \emph{et~al.}
\newblock \bibinfo{title}{Thin-film lithium niobate optical modulators with an
  extrapolated bandwidth of 170 ghz}.
\newblock \emph{\bibinfo{journal}{Advanced Photonics Research}}
  \textbf{\bibinfo{volume}{4}}, \bibinfo{pages}{2200216}
  (\bibinfo{year}{2023}).

\bibitem{Karami2026}
\bibinfo{author}{Karami, F.}, \bibinfo{author}{Thapalia, P.} \&
  \bibinfo{author}{Fathpour, S.}
\newblock \bibinfo{title}{Integrated quantum photonics on thin-film lithium
  niobate}.
\newblock \emph{\bibinfo{journal}{Prog. Quantum Electron.}}
  \textbf{\bibinfo{volume}{106}}, \bibinfo{pages}{100614}
  (\bibinfo{year}{2026}).

\bibitem{stokowski2023}
\bibinfo{author}{Stokowski, H.~S.} \emph{et~al.}
\newblock \bibinfo{title}{Integrated quantum optical phase sensor in thin film
  lithium niobate}.
\newblock \emph{\bibinfo{journal}{Nat. Commun.}} \textbf{\bibinfo{volume}{14}},
  \bibinfo{pages}{3355} (\bibinfo{year}{2023}).

\bibitem{park2024}
\bibinfo{author}{Park, T.} \emph{et~al.}
\newblock \bibinfo{title}{Single-mode squeezed-light generation and tomography
  with an integrated optical parametric oscillator}.
\newblock \emph{\bibinfo{journal}{Sci. Adv.}} \textbf{\bibinfo{volume}{10}},
  \bibinfo{pages}{eadl1814} (\bibinfo{year}{2024}).

\bibitem{chen2024adapted}
\bibinfo{author}{Chen, P.-K.} \emph{et~al.}
\newblock \bibinfo{title}{Adapted poling to break the nonlinear efficiency
  limit in nanophotonic lithium niobate waveguides}.
\newblock \emph{\bibinfo{journal}{Nature Nanotechnology}}
  \textbf{\bibinfo{volume}{19}}, \bibinfo{pages}{44--50}
  (\bibinfo{year}{2024}).

\bibitem{tripathi2026}
\bibinfo{author}{Tripathi, A.}, \bibinfo{author}{Bullock, M.~S.},
  \bibinfo{author}{Thapalia, P.} \emph{et~al.}
\newblock \bibinfo{title}{Sidewall-poled nanophotonic lithium niobate with
  bidirectional characterization}.
\newblock \emph{\bibinfo{journal}{arXiv preprint arXiv:2608.20619}}
  (\bibinfo{year}{2026}).

\bibitem{khalatpour2026roughness}
\bibinfo{author}{Khalatpour, A.}, \bibinfo{author}{Qi, L.},
  \bibinfo{author}{Fejer, M.~M.} \& \bibinfo{author}{Safavi-Naeini, A.~H.}
\newblock \bibinfo{title}{Roughness-limited performance in ultra-low-loss
  lithium niobate cavities}.
\newblock \emph{\bibinfo{journal}{Advanced Optical Materials}}
  \textbf{\bibinfo{volume}{14}}, \bibinfo{pages}{e02355}
  (\bibinfo{year}{2026}).

\bibitem{Franken2026}
\bibinfo{author}{Franken, C. A.~A.} \emph{et~al.}
\newblock \bibinfo{title}{Milliwatt-level uv generation using sidewall poled
  lithium niobate}.
\newblock \emph{\bibinfo{journal}{Nature Communications}}
  \textbf{\bibinfo{volume}{17}}, \bibinfo{pages}{3651} (\bibinfo{year}{2026}).

\bibitem{sabatti2025nanodomain}
\bibinfo{author}{Sabatti, A.}, \bibinfo{author}{Kellner, J.},
  \bibinfo{author}{Chapman, R.~J.} \& \bibinfo{author}{Grange, R.}
\newblock \bibinfo{title}{Nanodomain poling unlocking backward nonlinear light
  generation in thin film lithium niobate}.
\newblock \emph{\bibinfo{journal}{Nanophotonics}}
  \textbf{\bibinfo{volume}{14}}, \bibinfo{pages}{4729--4737}
  (\bibinfo{year}{2025}).

\bibitem{kwolek2026ultra}
\bibinfo{author}{Kwolek, R.} \emph{et~al.}
\newblock \bibinfo{title}{Ultra-broadband, low-loss wavelength combiners and
  filters: Novel designs and experiments in thin-film lithium niobate}.
\newblock \emph{\bibinfo{journal}{arXiv preprint arXiv:2603.27034}}
  (\bibinfo{year}{2026}).

\bibitem{Andersen2016}
\bibinfo{author}{Andersen, U.~L.}, \bibinfo{author}{Gehring, T.},
  \bibinfo{author}{Marquardt, C.} \& \bibinfo{author}{Leuchs, G.}
\newblock \bibinfo{title}{30 years of squeezed light generation}.
\newblock \emph{\bibinfo{journal}{Phys. Scr.}} \textbf{\bibinfo{volume}{91}},
  \bibinfo{pages}{053001} (\bibinfo{year}{2016}).

\bibitem{wu2026breaking}
\bibinfo{author}{Wu, B.-H.}, \bibinfo{author}{Mehrabad, M.~J.},
  \bibinfo{author}{Yu, M.} \& \bibinfo{author}{Englund, D.}
\newblock \bibinfo{title}{Breaking on/off-coupling loss degeneracies via
  bidirectional nonlinear optics}.
\newblock \emph{\bibinfo{journal}{Physical Review Applied}}
  \textbf{\bibinfo{volume}{26}}, \bibinfo{pages}{014053}
  (\bibinfo{year}{2026}).

\bibitem{Chen2026universal}
\bibinfo{author}{Chen, H.} \emph{et~al.}
\newblock \bibinfo{title}{Universal loss and gain characterization inside
  photonic integrated circuits}.
\newblock \emph{\bibinfo{journal}{Nature Photonics}}
  \textbf{\bibinfo{volume}{20}}, \bibinfo{pages}{386--391}
  (\bibinfo{year}{2026}).

\bibitem{beaudoin2025towards}
\bibinfo{author}{Beaudoin, L.} \emph{et~al.}
\newblock \bibinfo{title}{Towards {$>15$~dB} continuous-wave squeezed light
  generation and measurement in lithium niobate nanophotonics}.
\newblock \bibinfo{howpublished}{In \textit{CLEO: Applications and Technology},
  JPS200\_211 (Optica Publishing Group)} (\bibinfo{year}{2025}).

\bibitem{sano2024effects}
\bibinfo{author}{Sano, Y.}, \bibinfo{author}{Taguchi, Y.},
  \bibinfo{author}{Oguchi, K.} \& \bibinfo{author}{Ozeki, Y.}
\newblock \bibinfo{title}{Effects of higher-order spatial modes on the
  squeezing level in optical parametric amplification with waveguides}.
\newblock \emph{\bibinfo{journal}{J. Opt. Soc. Am. B}}
  \textbf{\bibinfo{volume}{41}}, \bibinfo{pages}{183--190}
  (\bibinfo{year}{2024}).

\bibitem{lasercomponents_hqe}
\bibinfo{organization}{{Laser Components GmbH}}.
\newblock \emph{\bibinfo{title}{High Quantum Efficiency Photo Diodes ({HQE}
  Detectors)}} (\bibinfo{year}{2020}).
\newblock \bibinfo{note}{Datasheet, available at
  \url{https://www.lasercomponents.com/en/product/high-quantum-efficiency-photodiodes/}}.

\bibitem{Bourassa2021Blueprint}
\bibinfo{author}{Bourassa, J.~E.} \emph{et~al.}
\newblock \bibinfo{title}{Blueprint for a scalable photonic fault-tolerant
  quantum computer}.
\newblock \emph{\bibinfo{journal}{Quantum}} \textbf{\bibinfo{volume}{5}},
  \bibinfo{pages}{392} (\bibinfo{year}{2021}).
\newblock \urlprefix\url{https://doi.org/10.22331/q-2021-02-04-392}.

\bibitem{yanagimoto2026programmable}
\bibinfo{author}{Yanagimoto, R.} \emph{et~al.}
\newblock \bibinfo{title}{Programmable on-chip nonlinear photonics}.
\newblock \emph{\bibinfo{journal}{Nature}} \textbf{\bibinfo{volume}{649}},
  \bibinfo{pages}{330--337} (\bibinfo{year}{2026}).

\bibitem{Li2024}
\bibinfo{author}{Li, X.} \emph{et~al.}
\newblock \bibinfo{title}{Advancing large-scale thin-film {PPLN} nonlinear
  photonics with segmented tunable micro-heaters}.
\newblock \emph{\bibinfo{journal}{Photonics Research}}
  \textbf{\bibinfo{volume}{12}}, \bibinfo{pages}{1703--1708}
  (\bibinfo{year}{2024}).

\bibitem{shi2025squeezed}
\bibinfo{author}{Shi, X.} \emph{et~al.}
\newblock \bibinfo{title}{Squeezed light generation in periodically poled
  thin-film lithium niobate waveguides}.
\newblock \emph{\bibinfo{journal}{Nanophotonics}}
  \textbf{\bibinfo{volume}{14}}, \bibinfo{pages}{4721--4727}
  (\bibinfo{year}{2025}).

\bibitem{he2019low}
\bibinfo{author}{He, L.} \emph{et~al.}
\newblock \bibinfo{title}{Low-loss fiber-to-chip interface for lithium niobate
  photonic integrated circuits}.
\newblock \emph{\bibinfo{journal}{Optics Letters}}
  \textbf{\bibinfo{volume}{44}}, \bibinfo{pages}{2314--2317}
  (\bibinfo{year}{2019}).

\bibitem{chen2023ultrabroadband}
\bibinfo{author}{Chen, H.}, \bibinfo{author}{Ma, F.}, \bibinfo{author}{Chen,
  K.} \& \bibinfo{author}{Dong, J.}
\newblock \bibinfo{title}{An ultrabroadband and cost-effective edge coupler for
  efficient thin film lithium niobate photonics}.
\newblock \emph{\bibinfo{journal}{Photonics}} \textbf{\bibinfo{volume}{10}},
  \bibinfo{pages}{760} (\bibinfo{year}{2023}).

\bibitem{chen2014experimental}
\bibinfo{author}{Chen, M.}, \bibinfo{author}{Menicucci, N.~C.} \&
  \bibinfo{author}{Pfister, O.}
\newblock \bibinfo{title}{Experimental realization of multipartite entanglement
  of 60 modes of a quantum optical frequency comb}.
\newblock \emph{\bibinfo{journal}{Physical review letters}}
  \textbf{\bibinfo{volume}{112}}, \bibinfo{pages}{120505}
  (\bibinfo{year}{2014}).

\bibitem{roslund2014wavelength}
\bibinfo{author}{Roslund, J.}, \bibinfo{author}{De~Araujo, R.~M.},
  \bibinfo{author}{Jiang, S.}, \bibinfo{author}{Fabre, C.} \&
  \bibinfo{author}{Treps, N.}
\newblock \bibinfo{title}{Wavelength-multiplexed quantum networks with
  ultrafast frequency combs}.
\newblock \emph{\bibinfo{journal}{Nature Photonics}}
  \textbf{\bibinfo{volume}{8}}, \bibinfo{pages}{109--112}
  (\bibinfo{year}{2014}).

\bibitem{eldan2026multiplexed}
\bibinfo{author}{Eldan, A.}, \bibinfo{author}{Gillon, O.},
  \bibinfo{author}{Lagemi, A.}, \bibinfo{author}{Furman, E.~F.} \&
  \bibinfo{author}{Pe’er, A.}
\newblock \bibinfo{title}{Multiplexed processing of quantum information across
  an ultrawide optical bandwidth}.
\newblock \emph{\bibinfo{journal}{Science Advances}}
  \textbf{\bibinfo{volume}{12}}, \bibinfo{pages}{eadw5085}
  (\bibinfo{year}{2026}).

\bibitem{asavanant2022}
\bibinfo{author}{Asavanant, W.} \& \bibinfo{author}{Furusawa, A.}
\newblock \emph{\bibinfo{title}{Optical Quantum Computers: A Route to Practical
  Continuous Variable Quantum Information Processing}}
  (\bibinfo{publisher}{AIP Publishing}, \bibinfo{address}{Melville, New York},
  \bibinfo{year}{2022}).

\bibitem{svanberg2026noise}
\bibinfo{author}{Svanberg, E. A.~T.}, \bibinfo{author}{Voigt, D.} \&
  \bibinfo{author}{Adya, V.}
\newblock \bibinfo{title}{Noise modelling of waveguide based squeezed light
  sources}.
\newblock \emph{\bibinfo{journal}{Class. Quantum Grav.}}
  \textbf{\bibinfo{volume}{43}}, \bibinfo{pages}{135006}
  (\bibinfo{year}{2026}).

\end{thebibliography}

\end{document}